\pdfoutput=1
\documentclass[10pt, journal, letterpaper]{IEEEtran}

\PassOptionsToPackage{hyphens}{url}\usepackage[colorlinks,allcolors=black]{hyperref}

\usepackage{listings}
\usepackage{soul}
\usepackage{pgf}
\usepackage{multirow}
\usepackage{subfigure}
\usepackage{gensymb}
\usepackage{textcomp}
\usepackage{xcolor}
\usepackage[font=footnotesize,format=plain,labelformat=simple,labelsep=period]{caption}% http://ctan.org/pkg/caption
\usepackage{balance}
\usepackage{amsmath}
\usepackage{amssymb}
\usepackage{url}

\usepackage{cite}

\definecolor{dkgreen}{rgb}{0,0.6,0}
\definecolor{gray}{rgb}{0.5,0.5,0.5}
\definecolor{mauve}{rgb}{0.58,0,0.82}

\usepackage{letltxmacro}

\makeatletter
\def\blfootnote{\xdef\@thefnmark{}\@footnotetext}
\makeatother

\def\ver{2}

\def\StartVersionOne{\ifnum\ver=1}

\def\StartVersionTwo{\ifnum\ver=2}

\DeclareUnicodeCharacter{02B9}{'}

\newcommand{\blind}[1]{\ifnum\ver=1 #1\fi}
\newcommand{\normal}[1]{\ifnum\ver=2 #1\fi}
\begin{document}

\title{Orbital AI over Space Computing: Opportunities, Challenges, and Sustainable Architectures}

% \author{
% \IEEEauthorblockN{
% Long Chen\IEEEauthorrefmark{1},
% Cheng Pan\IEEEauthorrefmark{1},
% Zhe Chen\IEEEauthorrefmark{3},
% Zheng Lin\IEEEauthorrefmark{2},
% Haoyuan Zhao\IEEEauthorrefmark{1},
% Yi Ching Chou\IEEEauthorrefmark{1}, \\
% Hao Fang\IEEEauthorrefmark{1},
% Cong Zhang\IEEEauthorrefmark{1},
% Jiangchuan Liu\IEEEauthorrefmark{1}
% }

% \IEEEauthorblockA{\IEEEauthorrefmark{1}School of Computing Science, Simon Fraser University, Canada}

% \IEEEauthorblockA{\IEEEauthorrefmark{2}Department of Electrical and Computer Engineering, The University of Hong Kong, China}

% \IEEEauthorblockA{\IEEEauthorrefmark{3}Institute of Space Internet, Fudan University, China}

% Emails: longchen.cs@ieee.org, chengpan@ieee.org, zhechen@fudan.edu.cn, linzheng@eee.hku.hk, hza127@sfu.ca, \\ ycchou@sfu.ca,  fanghaof@sfu.ca, congz@sfu.ca,  jcliu@sfu.ca
% }

% \maketitle
% \blfootnote{Long Chen and Cheng Pan contributed equally to this work.}

% % For adding page numbers
% \thispagestyle{plain}
\pagestyle{plain}

\author{
Long Chen\textsuperscript{*}, Cheng Pan\textsuperscript{*}, Zhe Chen, Zheng Lin,
Haoyuan Zhao, Yi Ching Chou, \\
Hao Fang, Cong Zhang, and Jiangchuan Liu
}

\maketitle

\blfootnote{
Long Chen, Cheng Pan, Haoyuan Zhao, Yi Ching Chou,
Hao Fang, Cong Zhang, and Jiangchuan Liu are with
the School of Computing Science, Simon Fraser
University, Canada; Zheng Lin is with the Department
of Electrical and Computer Engineering, The University
of Hong Kong, China; Zhe Chen is with the Institute
of Space Internet, Fudan University, China.

\textsuperscript{*}Long Chen and Cheng Pan contributed equally to this work.

% Emails: longchen.cs@ieee.org, chengpan@ieee.org,
% zhechen@fudan.edu.cn, linzheng@eee.hku.hk,
% hza127@sfu.ca, ycchou@sfu.ca, fanghaof@sfu.ca,
% congz@sfu.ca, jcliu@sfu.ca.
}

% For adding page numbers
\thispagestyle{plain}
\pagestyle{plain}

\begin{abstract}
The growing energy demand of artificial intelligence (AI) is motivating
interest in space computing powered by virtually unlimited solar energy. Recent advances in Low Earth Orbit (LEO) mega-constellations provide a natural foundation for this vision. 
Their significance, however, extends beyond merely relocating computation workloads from ground to near-Earth space. We advocate \emph{Orbital AI} as a constellation-scale, orbit-native AI paradigm that coordinates
learning, inference, and autonomous decision-making across space--ground
platforms. We emphasize that orbital conditions should be treated as architectural primitives
rather than after-the-fact constraints, given the dual role of the Sun: both as the
primary source of locally harvested orbital energy and a driver of
radiation and space weather risks that can disrupt computing and increase
energy stress. We systematically examine the \emph{Radiation-Adaptive Space Computing
Continuum}, an orbit-aware space computing architecture that seamlessly combines predictive workload migration, shared orbital
energy, and federated space--ground orchestration to sustain Orbital AI under
changing environmental and resource conditions. We discuss its design
principles, enabling technologies, and open challenges toward future
6G-integrated orbital computing.
\end{abstract}

\vspace{0.5em}

\section{Introduction}
\label{sec:intro}

The rapid growth of artificial intelligence (AI) is turning computation into an
infrastructure-scale energy challenge. The International Energy Agency projects that
global data center electricity consumption will roughly double by 2030, with AI data
centers growing especially
fast.\footnote{\url{https://www.iea.org/reports/energy-and-ai}, [Online; accessed May 7,
2026]} This raises a critical question regarding the physical footprint of future
computing infrastructure: {\em where should these workloads be located?}

Since the Industrial Revolution, humanity has been burning the
ancient sunlight left behind by the Carboniferous age, turning
fossil fuels buried for hundreds of millions of years into
steam and then electricity. Recent decades have seen humanity started pushing communication and computing infrastructure
into the exosphere, sending machines beyond the shelter of the
blue planet to face the solar wind, cosmic rays, and endless
darkness. There is no atmosphere to protect them there, but
there is the most primal and abundant source of energy:
the thermonuclear fire of the Sun,  averaging 
$1,361$~W/m$^2$ at near-Earth space,\footnote{\url{https://www.earth.gsfc.nasa.gov/climate/projects/solar-irradiance-science},
[Online; accessed May 6, 2026]} which would be harvested for \emph{space computing}~\cite{zhao2026orbittransit,wang2023satellitecomputing,aili2025carbon}.

Recent advances in Low Earth Orbit (LEO) mega-constellations provide a natural foundation for this vision. 
Their significance, however, extends beyond merely relocating computation from ground to near-Earth space. We emphasize that orbital conditions should be treated as architectural primitives
rather than after-the-fact constraints. In particular, the Sun plays a dual role: it supplies the energy but also drives most radiation
and space-weather risks.
LEO satellites possess limited onboard
energy and experience different sunlight and radiation conditions at different orbital positions, including frequent eclipses.  AI workloads further tighten this resource budget:
sustained onboard computation must operate within strict thermal and power limits, while
compute-intensive inference can place substantial pressure on satellite energy
reserves~\cite{xing2024deciphering}. During eclipse, satellites rely on batteries
constrained by satellite size, weight, and power-system limits. Space-weather hazards introduce another
stressor: solar energetic particles can trigger single-event upsets, cumulative exposure
degrades electronics, and geomagnetic storms heat the upper atmosphere and increase
orbital drag. In February 2022, 38 of 49 newly launched Starlink satellites were lost
after storm-driven density growth~\cite{kakoti2023unveiling}. Radiation hardening can
reduce device-level vulnerability, yet it cannot eliminate system-level disruptions or
the additional energy required for \mbox{protection and
recovery~\cite{lopez2023comparison,lee2023sub}}.

We therefore advocate \emph{Orbital AI} as a constellation-scale, orbit-native AI paradigm that coordinates
learning, inference, and autonomous decision-making across Earth-orbiting
platforms, potentially spanning low, medium, and geostationary orbits.
The``orbital'' here denotes not merely location, but orbit-native application design
that exploits predictable orbital motion and inter-satellite cooperation, e.g., for global weather forecasting and early disaster warning.

Supporting Orbital AI calls for an orbit-aware space
computing infrastructure that exposes orbital dynamics, resource availability, and
environmental risk to application placement and execution. Unlike the established
terrestrial cloud hierarchy, an orbital constellation can be designed as a distributed
peer-to-peer fabric in which satellites cooperate as peers. They need not be identical;
what matters is that their capabilities can be exposed and coordinated through common
interfaces, so as to enable \emph{resource fluidity}. Resources
need not remain tied to where they originate, but can be repositioned as service demand
and orbital conditions change~\cite{zhao2026orbittransit}. In particular, orbital mobility 
becomes a resource for placing, carrying, and delivering computation and data. In a \emph{space-data/space-compute} mode, models remain near orbital observations,
reducing downlink volume and response latency.
In a \emph{ground-data/space-compute} mode, data or workloads are moved to orbital
infrastructure to exploit advantages such as solar energy.
In either mode, orbit-native execution coordinates dataflows,
model placement, and, when needed, execution state with orbital motion
and inter-satellite contacts, balancing transfer cost against data locality
and energy availability. 

Such cooperation also requires service continuity across space and ground.
Standardization efforts such as 3GPP non-terrestrial network (NTN) specifications are
incorporating satellite and aerial platforms into an emerging space--terrestrial
fabric~\cite{mahboob2024revolutionizing}.\footnote{\url{https://www.3gpp.org/technologies/ntn-overview},
[Online; accessed May 7, 2026]} This fabric should connect the two infrastructures
without forcing them into the same architecture. The orbital side can retain its
peer-to-peer, mobility-driven nature, while terrestrial clouds provide complementary
resources when execution in orbit becomes unfavorable. Prior LEO studies show
that mobility-assisted carry-offload strategies can reduce onboard energy use by up to
6.7$\times$ and, when combined with hybrid routing, decrease battery consumption by
approximately 47\%~\cite{zhao2026orbittransit}. As orbital motion continuously
changes connectivity, workloads and execution state may need to move across LEO satellites
and between space and ground. Generative and agentic AI make such coordination
increasingly stateful, since a single request may continue across multiple \mbox{nodes and
services.}

\begin{figure}[tb!]
    \centering
    \includegraphics[width=1\linewidth]{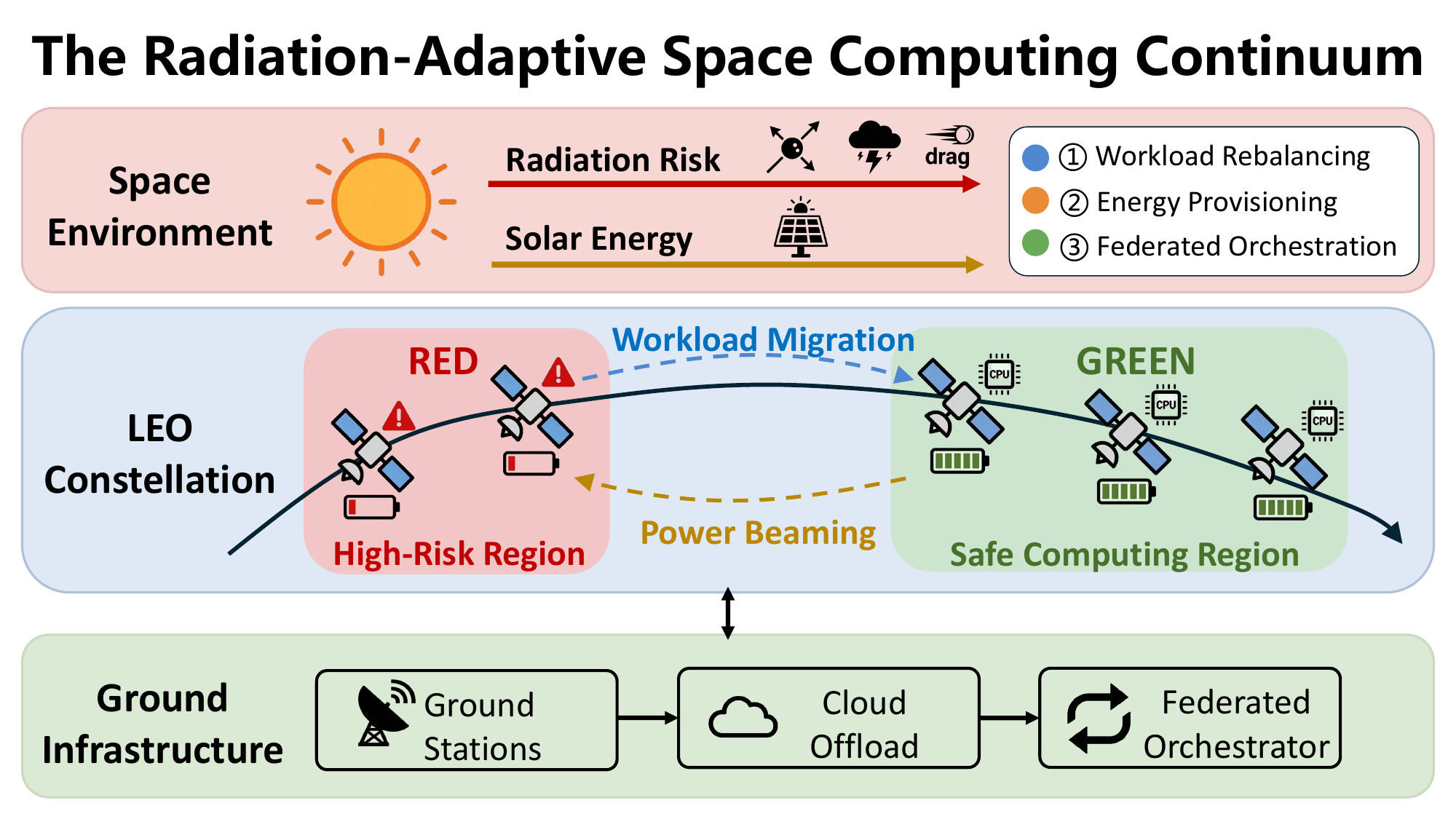}%
    \caption{Radiation-Adaptive Space Computing Continuum as orbit-aware infrastructure for orbit-native AI.}
    % \captionsetup{skip=5pt} % Reduces space between figure and caption
    \label{fig:continuum}
    \vspace{-3mm}
\end{figure}

In this article, we systematically examine the \emph{Radiation-Adaptive Space Computing
Continuum}, an orbit-aware space computing architecture supporting
orbit-native AI under environmental stress (Fig.~\ref{fig:continuum}). Three coupled
mechanisms support this objective. First, predictive workload migration moves
computation and execution state away from high-risk regions. Second, laser-based power
beaming allows harvested energy to be shared across the constellation as demand shifts,
while increasingly precise optical operations provide relevant enabling
capabilities~\cite{steindorfer2025space}. Third, federated space--ground orchestration
coordinates resources across operators and between space and ground. Together, these
mechanisms form a unified control framework for deploying and sustaining
orbit-native AI tasks and their execution state as orbital conditions change.

\section{Orbit-Aware Computing in Harsh Space Weather}
\label{sec:space_weather}

Supporting orbit-native AI requires more than deploying computers in space. Unlike
terrestrial data centers, orbital nodes are mobile, locally energy-constrained,
difficult to repair, and may be exposed to the same regional disturbance.
When satellites face increasing radiation
or energy stress, workloads and execution state can be
shifted to healthier nodes to maintain AI services.
Meanwhile, protection and recovery consume additional
onboard energy, further increasing resource pressure
during widespread \mbox{space-weather disturbances}.

Space weather broadly includes energetic-particle events, cumulative radiation exposure,
and geomagnetic disturbances driven by solar activity. Their intensity, duration, and
affected orbital regions vary over time. Energetic particles can cause transient faults
in electronics, cumulative exposure gradually degrades components, and geomagnetic storms
can alter upper-atmospheric density and orbital drag. In this article, \emph{recovery}
refers to the post-disturbance operations needed to restore normal service, including
reinitializing affected computing and control functions, reacquiring communication or
attitude states, and performing orbit \mbox{maintenance when necessary.}

\subsection{Solar Activity and Correlated Failures}

During active solar periods, independent-failure assumptions may no
longer hold. Elevated particle flux and geomagnetic disturbances can affect multiple
satellites within the same orbital region, reducing compute availability, link stability,
and battery headroom at the same time. During the aforementioned February 2022 Starlink
event, satellites deployed near 210~km experienced a reported increase of
up to 50\% in atmospheric drag relative to previous launches, contributing to the fleet
loss and illustrating the consequences of shared \mbox{environmental exposure~\cite{kakoti2023unveiling}}.

The predictability of these effects also varies by scale. Individual particle strikes
are stochastic and cannot be forecast precisely, whereas periods and regions of elevated
space-weather risk can be estimated at coarser time scales from solar observations,
operational indices, and satellite telemetry. For orbital computing, these regional risk
estimates are more useful than attempting to predict individual faults.

This correlated risk calls for proactive, orbit-aware control. Instead
of waiting for individual satellites to fail and then rerouting around them, the system
should treat space weather as a core scheduling input. Workloads, network routes, and energy reserves must
be proactively adjusted before satellites in a predicted
high-risk region experience computing disruptions or
thermal stress.

\subsection{Vulnerability of the Optical Inter-Satellite Mesh}

The  orbit-aware infrastructure relies on high-capacity optical
ISLs.\footnote{\url{https://www.sda.mil/wp-content/uploads/2023/12/SDA-OISL-Standard-v2.1.2.pdf},
[Online; accessed May 7, 2026]} These links turn a constellation into a distributed
computing fabric, and they require accurate pointing, stable satellite control, and
dependable routing control-plane state. Radiation can cause transient faults such as bit
flips in memory, registers, or control logic, disrupting data and execution without
permanently damaging the hardware. It can also lead to cumulative degradation or latch-up,
while thermal variation and safe-mode operation may reduce pointing stability or
temporarily take satellites out of service~\cite{lopez2023comparison}. A storm may therefore
destabilize several links within the same orbital region. Conventional routing can react
after a link fails; orbital computing also needs preparation before the affected region
loses substantial capacity.

\subsection{The Energy and Radiation Feedback Loop}

During a solar
storm, a satellite may need energy for protection, recovery, and orbit maintenance.
During eclipse, that energy must come from the battery. Meanwhile, computation workloads
and traffic forwarding also draw from the same battery. This creates a feedback loop:
space radiation increases energy demand, lower battery levels reduce compute and
communication headroom, and the remaining satellites must carry more load. Device-level
hardening remains necessary, and recent device studies continue to improve
radiation-tolerant electronics~\cite{lee2023sub}. However, hardening alone cannot solve
this system-level problem. It does not remove correlated environmental stress or the
extra energy spent on survival operations when radiation intensity increases.

Sustaining orbit-native applications therefore requires coordination
across layers. Workloads should move away from high-risk regions, energy should be
provisioned where batteries are strained, and network control should account for both
radiation and power state. The rest of this article develops this cross-layer response.

Existing studies address important parts of this problem separately.
Work on 6G NTNs and satellite computing focuses mainly on connectivity,
mobility, and the computing substrate~\cite{mahboob2024revolutionizing,wang2023satellitecomputing},
while satellite-edge studies consider workload placement and energy-efficient
offloading~\cite{zhao2026orbittransit}. In-orbit AI studies
emphasize cooperative onboard inference
and model partitioning, and
sustainable satellite networking considers energy efficiency and cross-orbit
resource sharing~\cite{aili2025carbon}.
In Orbital AI, these functions become tightly
coupled by the orbital environment: orbital motion and space
weather continually reshape where resources are available
and where distributed AI workloads can execute. The proposed continuum therefore coordinates workload
rebalancing, energy provisioning, and space--ground orchestration
within orbit-aware infrastructure for sustaining cooperative execution
under changing \mbox{orbital conditions}.
 
%%%%%%%%%%%%%%%%%%%%%%%%%%%%%%%%%%%%%%%%%%%%%%%%%%%%%%%%%%%%%%%%%%%%%%%%%%%%%%%
\section{Radiation-Aware Workload Rebalancing}
%这一节讲如何把计算任务从高风险区域迁走
\label{sec:rebalancing}
The first form of resource fluidity is the movement of computation.
In orbit-aware space computing, the network
serves both as a communication path and as the interconnect
among distributed compute nodes. When a satellite faces rising
radiation risk or low battery headroom, its workload can be shifted to
safer peers with greater energy headroom. Orbital motion creates recurring
opportunities for such relocation, but also makes timing critical. Unlike
terrestrial migration, workload movement in orbit should therefore be
predictive rather than merely reactive.

\subsection{From Reactive Routing to Predictive Rebalancing}

Conventional routing reacts after failure, which is poorly suited to correlated orbital disruptions. Nodes expected to recompute routes may themselves experience bit errors or unstable control links. Waiting for convergence wastes battery energy and risks propagating corrupted routing \mbox{control-plane state}.

A better approach uses space weather as an early warning. Individual particle strikes remain stochastic, whereas broader risk regions can be forecast on coarser time scales. A controller can map NOAA solar-radiation and geomagnetic-storm indices onto predicted trajectories,\footnote{\url{https://www.swpc.noaa.gov/noaa-scales-explanation}, [Online; accessed May 6, 2026]} then update exposure estimates with onboard radiation, thermal, attitude, and link telemetry. Satellites exceeding an operator-defined threshold for the next scheduling window are classified as high risk. Physics-based models and threshold rules provide a baseline; AI-assisted forecasting may improve resolution if it reports uncertainty and retains a conservative fallback.

This motivates predictive workload rebalancing. Empirical studies show that congested orbits can reach 98\% disk usage while neighboring orbits remain largely idle; migrating tasks across orbits over 150 to 300 minutes alleviates this imbalance and reduces energy stress on overloaded nodes~\cite{zhao2026orbittransit}. By shifting critical workloads to satellites with healthier batteries, reliable
links, and lower radiation exposure, the controller proactively adjusts compute
placement before the predicted conditions begin to degrade service.

\subsection{Coupling Compute and Forwarding via Orbital Mobility}

In conventional terrestrial networks,
intermediate nodes mainly forward traffic. In orbit-aware
space computing, satellites can both forward traffic
and execute computation. As orbital
motion changes connectivity and operating conditions, routing and compute
placement therefore become coupled decisions rather than separate ones. When
a satellite faces radiation or energy stress, the system should jointly decide
how traffic is forwarded and where the workload runs.

For example, an Earth observation satellite under radiation
stress may keep lightweight preprocessing locally while migrating
deeper inference to healthier nodes, potentially
reducing both raw-data transfer and task interruption.
This exemplifies the \emph{space-data/space-compute} mode:
a satellite serves as both sensor and compute node, while
deeper model stages can migrate across
cooperating satellites as battery, link, radiation,
and orbital conditions change.

\subsection{Enabling Capabilities and Early Evidence}

Predictive workload rebalancing can build on existing networking and AI-system capabilities. Source routing, such as SRv6,\footnote{\url{https://www.rfc-editor.org/rfc/rfc8754}, [Online; accessed May 7, 2026]} allows an ingress satellite or ground controller to encode explicit forwarding segments in packet headers. Intermediate satellites can follow these segments without recomputing distributed routes during a storm. This reduces reliance on control-plane state held by nodes that may be experiencing transient errors or repeated link changes.

Model partitioning provides the compute-side counterpart. Inference workloads can be split at selected layers or equipped with early exits, allowing a stressed satellite to execute only lightweight front-end processing and transfer compact intermediate features to healthier nodes. The split point should depend on tensor size, available ISL capacity, battery and thermal state, forecast radiation risk, and the remaining contact time. Model weights, partition metadata, feature schemas, and checkpoint versions must remain consistent across inter-satellite and space--ground interfaces.

A practical architecture also requires two-time-scale control. Fast local rules and preinstalled backup segments handle unexpected single-event faults and handovers. Slower global updates revise risk regions, dynamic formations, network slices, routing segments, and workload placement from forecasts and telemetry. This separation preserves space computing service continuity without requiring every event to trigger constellation-wide optimization.

%%%%%%%%%%%%%%%%%%%%%%%%%%%%%%%%%%%%%%%%%%%%%%%%%%%%%%%%%%%%%%%%%%%%%%%%%%%%%%%
\section{On-Demand Energy Provisioning}
\label{sec:energy}

The second form of resource fluidity is the movement of energy. For Orbital AI, the challenge is not an absence of solar input: near-Earth space receives
approximately $1,361$~W/m$^2$ above the atmosphere. The harder problem is the spatiotemporal
mismatch between where solar energy is harvested and where computation
requires it, particularly in the \emph{ground-data/space-compute} mode.
Mission-driven compute demand does not necessarily follow the illumination
cycle, and an urgent workload may coincide with eclipse, when the battery
must supply the computing load.

Workload rebalancing can partly address this mismatch by moving computation
toward satellites with better energy conditions. Yet, migration itself
consumes ISL capacity and battery power, and transferring large intermediate
states may offset the benefit. A complementary option is to move
\emph{energy toward data}. This is particularly useful when data are generated in orbit, as in the
\emph{space-data/space-compute} mode. The continuum can
therefore coordinate workload movement with energy
provisioning according to changing \mbox{orbital conditions}.

\subsection{The Physics of Orbital Power Beaming}
Wireless power transfer in orbit is limited by how accurately energy can be directed between satellites. A microwave system's longer wavelength produces a wider diffraction-limited beam, so useful delivery to a compact LEO receiver may require large apertures. These are difficult to accommodate within mass, volume, and attitude-control constraints. Optical transfer offers a different size--pointing tradeoff.

Laser transfer offers a compact option (Table~\ref{tab:laser_microwave}) because optical wavelengths permit a tighter beam. Under diffraction-limited assumptions, a 30~cm-class aperture near 1-\textmu m can retain a meter-scale footprint over a 1,000~km ISL. This is not an end-to-end efficiency claim. Actual capture depends on beam quality, vibration, pointing jitter, relative motion, receiver aperture, path length, and alignment.

Beyond beam geometry, practical transfer also depends on precise optical operation. Inter-satellite beams avoid clouds, rain, and dense-atmosphere absorption, but still require reliable acquisition, pointing, tracking, conversion, and heat rejection. A 1~MHz, approximately 17~W experiment with Jason-2 obtained 8.7 million valid returns in 110~s, achieved 5--27~\textmu m normal-point precision, and resolved reflector spacing from approximately 8 to 6~mm~\cite{steindorfer2025space}. These measurements demonstrate that high-precision optical
acquisition and tracking can be achieved for an orbiting target, but they do
not quantify end-to-end laser power transfer or charging efficiency.

Beyond optical delivery itself, practical orbital power beaming must account for the complete energy path. Solar energy is first collected and converted to electrical power at the power-bank satellite, then converted into an optical beam for transmission. Additional losses arise from pointing error and incomplete beam capture at the receiving satellite. The captured optical energy must then be converted back to electricity and stored in the battery, introducing further photovoltaic and charging losses. Transmitter pointing, receiver tracking, and thermal-control hardware also consume auxiliary power. Consequently, the useful energy finally stored in the receiving battery can be substantially lower than the harvested solar energy, and its exact value depends on the specific hardware and link geometry.

To quantify a representative portion of this chain, laser-based inter-satellite energy transfer incurs losses at both ends of the optical link. For a representative 808-nm semiconductor-laser/GaAs system~\cite{liu2025theoretical}, approximately 30\% of the electrical input is lost during electro-optical conversion at the power-bank satellite, while 44.9\% of the optical energy collected at the receiving satellite is lost during photoelectric conversion. Even with an ideal optical link, only about 38.6\% of the transmitter-side electrical energy becomes usable electrical energy at the receiver. This corresponds to approximately 2.59~kWh of transmitter energy for every 1~kWh delivered. Propagation, beam divergence, pointing, and receiver-aperture losses further increase the transfer overhead. Platform-dependent harvesting, battery-charging, storage, tracking, and attitude-control losses are excluded from this first-order estimate.

\begin{table}[t]
\caption{Microwave and laser beaming for inter-satellite power transfer.}
\label{tab:laser_microwave}
\centering
\footnotesize
\begin{tabular}{@{}p{0.22\columnwidth}p{0.3\columnwidth}p{0.35\columnwidth}@{}}
\hline
Aspect & Microwave & Laser \\
\hline
Beam behavior & Wider spread from longer wavelength & Tighter beam from optical wavelength \\
\hline
Hardware footprint & Large antennas often needed & Compact optics are feasible \\
\hline
Main constraint & Aperture and receiver size & Pointing and beam quality \\
\hline
Best fit & Large space power systems & Emergency or high-priority inter-satellite delivery \\
\hline
\end{tabular}
\end{table}
 
\subsection{Two Complementary Architectures}

\begin{figure}[tb!]
    \centering
    \includegraphics[width=1\linewidth]{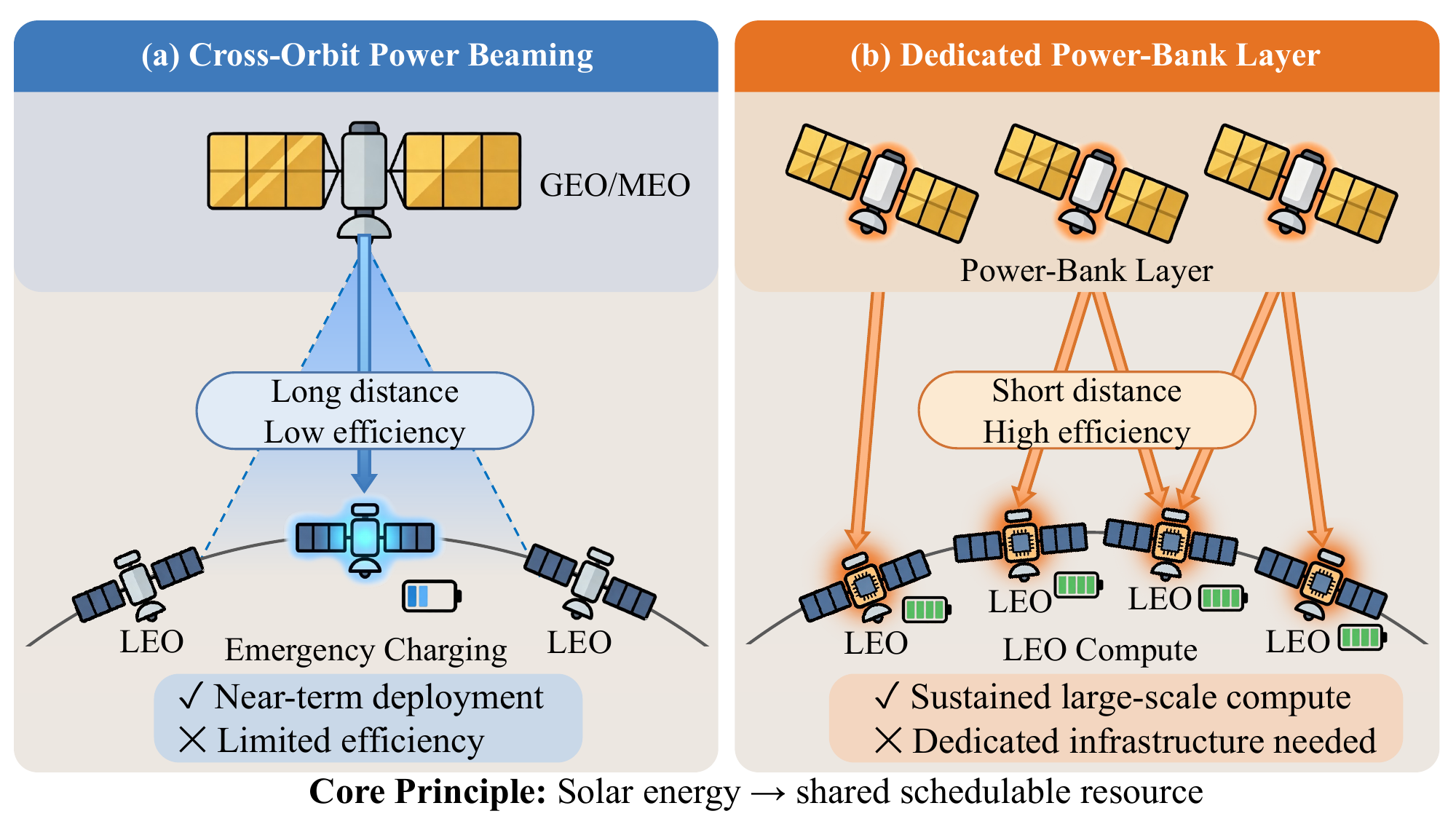}%
    \caption{Two complementary orbital laser power architectures.}
    % \captionsetup{skip=5pt} % Reduces space between figure and caption
    \label{fig:energy}
\end{figure}

The physics of laser power beaming suggests two complementary architectures, as illustrated in Fig.~\ref{fig:energy}. The first is cross-orbit power beaming. In this design, energy-rich MEO or GEO satellites provide short charging opportunities to energy-constrained LEO compute nodes. This approach is attractive in the near term because it can reuse part of the existing multi-orbit infrastructure. It is especially useful when a LEO satellite enters eclipse, experiences radiation stress, or needs extra energy to maintain service. The main limitation of cross-orbit power beaming is distance. A MEO or GEO satellite is far from the served LEO layer, so the laser beam spreads over a long path, and only a limited fraction can be collected by a compact receiver. As a result, this architecture is better suited for opportunistic support, emergency charging, or high-priority service protection, rather than continuous high-power delivery to many LEO compute nodes.

The second architecture is a dedicated orbital power-bank layer. Instead of relying on communication satellites in higher orbits, a purpose-built energy layer can be deployed closer to the LEO compute constellation. These satellites would harvest solar energy in favorable illumination conditions and beam power to compute nodes when local batteries are strained. By reducing the transfer distance, such a layer can improve collection efficiency and support more regular energy provisioning.

These two architectures serve different roles. Cross-orbit beaming offers a practical path for early deployment and emergency support. A dedicated power-bank layer is more suitable for large-scale, sustained orbital computing. Both follow the same principle: solar energy should not remain locked to the satellite that harvests it. It should become a shared resource that can be directed to where computation and battery stress are highest.

\subsection{Toward Shared Orbital Energy}

The two provisioning architectures operate on different time scales.
Cross-orbit beaming can provide near-term, opportunistic support by leveraging
existing higher-orbit assets, while a dedicated power-bank layer can offer more
regular provisioning as orbital computing scales. Both move beyond a
per-satellite energy model in which each node relies solely on its own solar
generation and battery storage.

In a shared orbital energy model, onboard batteries become local buffers
within a constellation-level resource rather than isolated energy sources.
Energy can then be directed to satellites when local supply is insufficient,
turning energy management from a per-satellite problem into a
constellation-level scheduling problem.

This shared-energy model also complements workload rebalancing. Energy
provisioning can reduce the need for emergency migration, while workload
rebalancing can relieve demand on energy-constrained nodes. The key design
question is therefore when to move computation and when
to move energy, and how to coordinate the two as orbital
\mbox{conditions change}.

%%%%%%%%%%%%%%%%%%%%%%%%%%%%%%%%%%%%%%%%%%%%%%%%%%%%%%%%%%%%%%%%%%%%%%%%%%%%%%%
\section{Federated Space-Ground Orchestration}
\label{sec:ecosystem}

The third form of resource fluidity extends across ownership boundaries.
Orbit-native AI pipelines may require workload and energy coordination across
independently operated orbital and ground systems. Providers such as SpaceX, Amazon, SES, AWS Ground Station, and Azure Orbital differ in coverage, availability, cost, and
service guarantees. Federation is therefore needed to discover and coordinate
resources across operators, turning otherwise fragmented capabilities into
schedulable services.

\subsection{Ground Resources as an Energy Relief Valve}

Ground infrastructure complements orbit-native execution
when onboard power is limited. LEO satellites periodically
transition between sunlit and eclipse phases, creating
fluctuations that constrain onboard computing and
multi-hop forwarding.
Prior studies show that mobility-assisted
data delivery, combined with inter-satellite routing,
can reduce onboard battery consumption and improve
ground-station \mbox{resource utilization
~\cite{zhao2026orbittransit}}.

When satellites experience low battery, high forwarding load, or radiation-induced stress, routing traffic across multiple inter-satellite hops can drain energy needed for essential functions. Early downlinking to terrestrial networks can therefore be more efficient when suitable ground contacts exist. Ground Station as a Service (GSaaS) facilitates this approach by providing on-demand access to distributed commercial stations, selecting receivers by bandwidth, latency, cost, and reliability. GSaaS can serve as an active control point for orbit-aware orchestration, dynamically determining which workflow stages remain in orbit and which are offloaded while preserving their dependencies and recoverable state.

\subsection{Incentive-Compatible Market Mechanisms}

Cross-operator coordination requires incentives because availability, cost, maintenance exposure, and commitments are private and time-varying. A node may urgently need compute, power, or downlink capacity while another has a temporary surplus. Allocation must therefore account for pricing, truthful reporting, participation, and service-level constraints.

A reverse auction fits this setting because one requester can solicit offers from several providers. The requester broadcasts its demand, candidate providers bid according to available capacity and private cost, and the controller selects feasible bids under delay, energy, reliability, and contact-window constraints. Chou et al.~\cite{chou2026dream} demonstrated this mechanism in a Federated Cross-orbit Satellite Network (FCSN). Their evaluation improved battery cycle-life conservation by up to 64\% and reduced end-to-end delay by 82\% against \mbox{standard baselines}.

Two mechanism properties are central. Incentive compatibility encourages providers to report costs truthfully instead of manipulating selection. Individual rationality ensures that an accepted payment covers the provider's participation cost. These properties do not remove operational constraints; they allow fragmented capabilities to be represented as price-signaled, schedulable services within those constraints.

\subsection{The Unified Continuum}

\begin{figure}[tb!]
    \centering
    \includegraphics[width=1\linewidth]{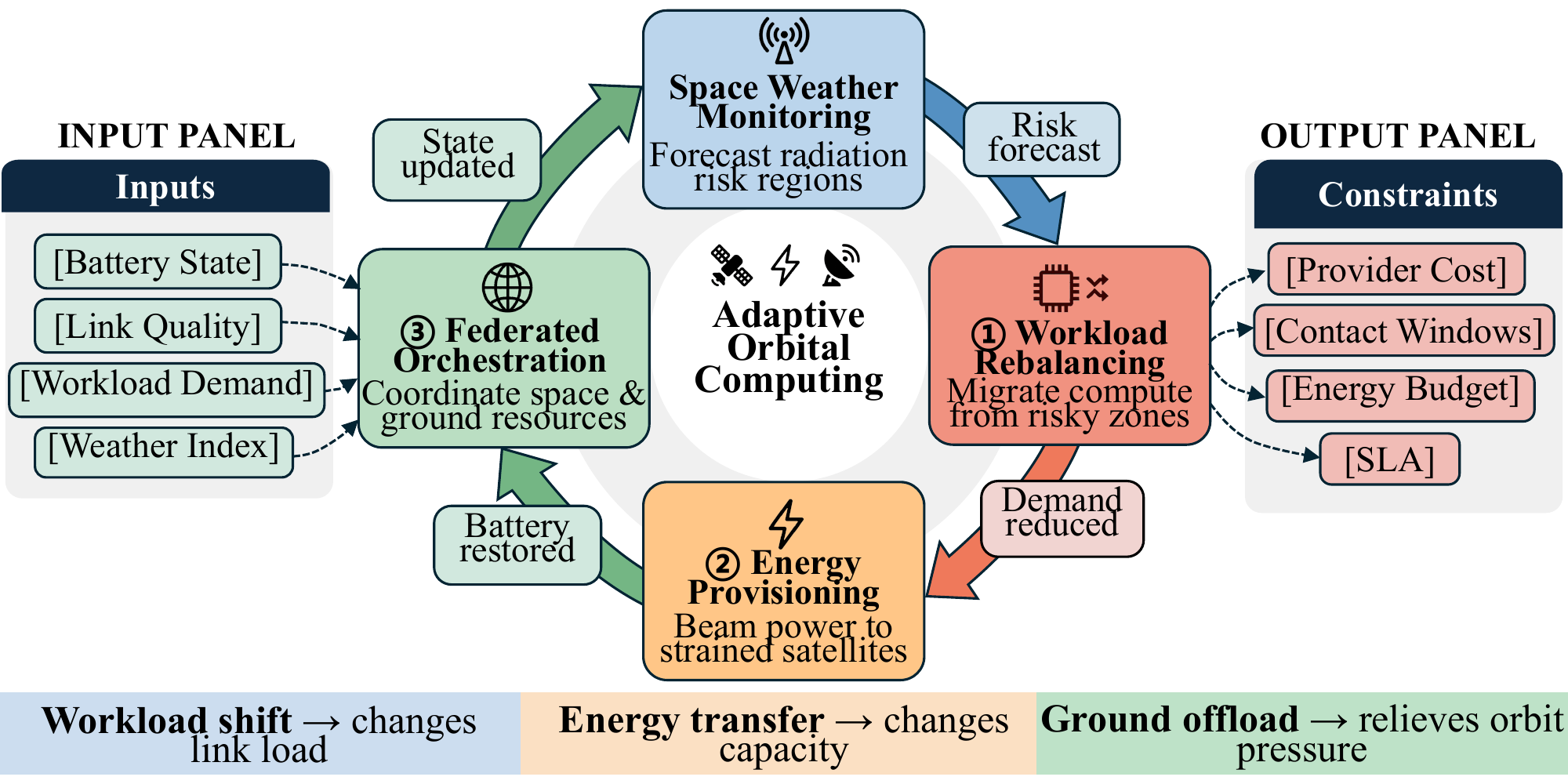}%
    \caption{Unified orbit-aware control loop for orbit-native AI.}
    % \captionsetup{skip=5pt} % Reduces space between figure and caption
    \label{fig:unified}
\end{figure}

Fig.~\ref{fig:unified} summarizes the orbit-aware control loop supporting orbit-native AI. Rebalancing
shifts workloads away from high-risk regions, energy provisioning restores
battery headroom where continued execution is desirable, and federation makes
resources available across operators and between space and ground. These
actions are tightly coupled: migration changes link load and battery drain,
energy transfer changes which nodes can safely host computation, and ground
offload reshapes orbital traffic and execution-state exchange.
Networking provides the connective and coordination substrate
for this coupling: inter-satellite and space--ground links carry application
traffic, migrated workloads, execution states, and resource-state information,
while their connectivity and capacity constrain where computation can be placed
and how energy support and federated resources can be coordinated.
Their control should therefore be coordinated
under a common view of the changing orbital environment
and system state.

To provide initial infrastructure-level evidence, we implement a custom Python-based simulator using \emph{Python}~3.12.2, \emph{Skyfield}~1.54 for orbital propagation, and \emph{NetworkX}~3.3 for network-topology construction. The simulated constellation comprises four orbital shells at altitudes of 530--570~km, totaling 6,012 satellites, as summarized in TABLE~\ref{tab:radiation-constellation}. Each satellite maintains four ISLs: two to its neighboring satellites within the same orbit and two to the nearest satellites in the preceding and succeeding adjacent orbits. To emulate satellite-network traffic, we schedule 1,000 tasks in LEO satellite network among 165 Starlink GSs documented in FCC records.\footnote{\url{https://fcc.report/company/SpaceX-Services-Inc}, [Online; accessed May 6, 2026]}

\begin{table}[t]
\centering
\caption{Starlink constellation configuration in the experiment.}
\label{tab:radiation-constellation}
\begingroup
\footnotesize
\setlength{\tabcolsep}{2.5pt}
\begin{tabular}{lccccc}
\hline
Shell & Altitude (km) & Inclination ($^\circ$) & Planes & Sats./plane & No. of Satellites \\
\hline
Group 1 & 550 & 53.05 & 72 & 22  & 1,584 \\
Group 2 & 570 & 70.0  & 36 & 20  & 720 \\
Group 3 & 560 & 97.6  & 6  & 58  & 348 \\
Group 4 & 530 & 43.0  & 28 & 120 & 3,360 \\
\hline
\multicolumn{5}{l}{Total Number of Satellites} & 6,012 \\
\hline
\end{tabular}
\endgroup
\end{table}

Following OVATION Prime-2013~\cite{newell_ovation_2014}, we assign each satellite an auroral electron-energy-flux score based on its magnetic-latitude/local-time position. We then construct nested, graph-contiguous affected regions by starting from the highest-scoring satellite and repeatedly adding the highest-scoring satellite on the one-hop ISL frontier until $\lceil pN\rceil$ satellites are included, where $p\in{2\%,4\%,6\%,8\%,10\%}$ and $N=6{,}012$. Affected satellites are excluded from routing, workload execution, and energy transfer to model temporary service unavailability under radiation exposure. These fractions are controlled sensitivity settings rather than failure probabilities predicted by OVATION Prime-2013.

\begin{figure}[tb!]
    \centering
    \includegraphics[width=1\linewidth]{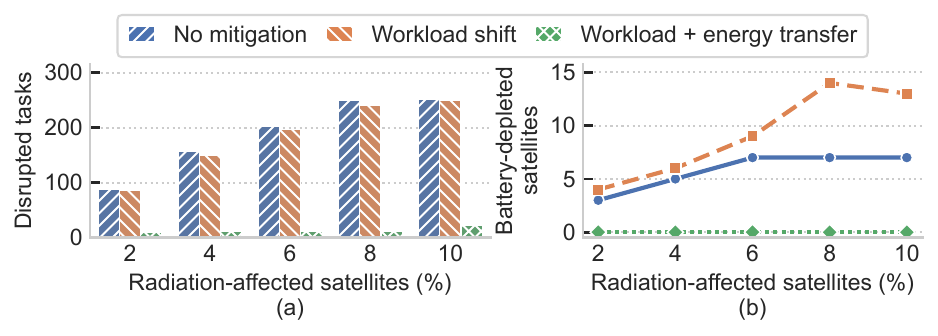}
    \caption{Feasibility evaluation of radiation-aware workload shifting and energy transfer under regional space-radiation events.}
    \label{fig:affected_tasks_by_radiation}
\end{figure}

Fig.~\ref{fig:affected_tasks_by_radiation} compares no mitigation, workload shifting, and workload shifting with energy transfer. Workload shifting alone reduces the average number of disrupted tasks only from 189.6 to 184.0 because rerouted tasks concentrate additional load on the remaining safe satellites. This concentration also increases the average number of battery-depleted satellites from 5.8 to 9.2. In contrast, combining workload shifting with energy transfer reduces disrupted tasks to 13.8, a 92.7\% reduction relative to no mitigation, while eliminating battery depletion in this scenario. These infrastructure-level results support joint workload and energy control
for service continuity; they do not establish end-to-end performance gains for
orbit-native AI.

Taken together, the continuum turns resource fluidity into orbit-aware
infrastructure support for orbit-native applications. Orbital mobility allows computation to be repositioned, while
shared energy can relieve local scarcity and federation extends these choices
across operators and ground infrastructure. Radiation makes such coordination
a resilience requirement rather than only an efficiency optimization.
Sustainable Orbital AI therefore requires joint hardware--software and
space--ground design rather than isolated per-satellite control.

%%%%%%%%%%%%%%%%%%%%%%%%%%%%%%%%%%%%%%%%%%%%%%%%%%%%%%%%%%%%%%%%%%%%%%%%%%%%%%%
\section{Challenges and Visions Beyond LEO}
\label{sec:frontiers}

The continuum builds on the greenfield nature of orbital
infrastructure by making resource fluidity a design principle
for orbit-native applications.
Turning this principle into operational infrastructure
requires orbit-aware resource coordination that preserves
cooperative execution under harsh and evolving
conditions.
This challenge becomes more acute as
computing extends beyond LEO
to layers with distinct orbital periods,
communication delays, and \mbox{resource constraints}.

\subsection{Routing and Reconvergence Under Correlated Faults}

Correlated regional faults make the network layer fragile. A radiation event can degrade an orbital arc and trigger repeated link-state changes across dense optical ISLs. Traditional link-state routing may then flood updates, reconverge slowly, or destabilize as topology evolves~\cite{li2024stable}.

The open question is how to preserve global reachability,
bounded reconvergence, and service continuity in such a
volatile optical mesh. This requires joint topology, routing, and control design: constellations should reduce correlated vulnerabilities, routing should reconverge with limited overhead, and the control plane must remain reachable even when large data-plane regions are degraded.

\subsection{Adaptive Orbital Intelligence}

The computing layer must adapt to radiation, energy, and thermal constraints. Orbital vacuum eliminates convection, not heat rejection. Accelerator waste heat must reach radiating surfaces, so sustained compute power is bounded by radiator area, emissivity, component and radiator temperatures, attitude, and duty cycle. High-performance accelerators also remain vulnerable to radiation-induced faults. Thermal headroom should therefore enter task placement with battery state, link capacity, and radiation risk.

Training and adaptation generally impose more sustained compute and memory demand, whereas inference may arrive in bursts tied to observation windows. Radiation faults can add error correction, memory scrubbing, retries, and checkpoint recovery. A scheduler should therefore distinguish baseline, burst, and recovery demand instead of representing an AI workload by one average-power value. This distinction determines when a model should execute locally, migrate, reduce precision, or wait for ground contact.

Generative and agentic workloads are more stateful: one request may span model
stages, tools, and data services. Their
stages and agent state should therefore move across orbit and
ground with radiation, energy, and contact conditions

Orbit-native AI pipelines must also adapt cooperatively at runtime. Satellites can lower precision, select smaller models,
use resource-efficient early-exit methods~\cite{cai2025reminisce},
or offload inference stages as radiation, battery, or thermal
margins change. These controls must preserve compatible intermediate representations across
cooperating stages, making adaptation an application-wide decision rather than
isolated \mbox{per-satellite tuning}.

\subsection{Relativistic and Thermal Challenges in Model Alignment}

Orbit-native AI tasks such as multi-view reconstruction and temporal fusion require precise time alignment. LEO satellites typically travel at about 7.5--7.8 kilometers per second. At representative LEO altitudes, special relativity causes an onboard clock to lose roughly 27--29 microseconds per day relative to a ground clock, while the weaker gravitational effect of general relativity recovers about 4--5 microseconds per day. The resulting offset depends on altitude but is typically around 20--25 microseconds per day~\cite{ashby2003relativity}.

Solar radiation pressure perturbs orbit and attitude, while direct solar heating changes structural dimensions and oscillator frequency. Eclipse transitions and geomagnetic drag introduce additional time-varying errors. These effects have little influence on the latency of a single inference call, but accumulated timing and geometry errors matter for precision navigation and timing, multi-satellite sensing, coherent processing, and space--ground model-split pipelines.

Uncalibrated timestamps may cause a model to fuse observations from slightly different physical instants. For example, at a target speed of 300 meters per second, a synchronization error of 25 microseconds corresponds to about 7.5 millimeters of motion. Such an error may be negligible for coarse classification but relevant to high-precision temporal fusion and coherent sensing. Orbit-native AI pipelines should therefore account for relativistic clock drift, orbit and attitude changes, thermal effects, and synchronization uncertainty at their system interfaces.

\subsection{Graceful Degradation and Lifecycle Resilience}

LEO computing satellites have finite service lifetimes, while routine
in-orbit repair or replacement remains difficult. In practice, a partially
degraded satellite may continue operating for some time, even as radiation,
battery aging, and repeated recovery gradually reduce its usable capacity and
increase the cost of maintaining service.

This degradation can propagate through the constellation. As an
unhealthy node becomes less capable, more of its workload must be absorbed by
neighboring satellites, placing additional pressure on their own resources and
potentially accelerating further degradation. Lifecycle resilience therefore
depends on recognizing when a node should continue serving, operate at reduced
load, or be removed from critical workloads before its degradation becomes a
system-wide burden.

\subsection{Cislunar and Beyond}

Beyond LEO, radiation exposure, changing illumination conditions, and longer
space--ground propagation delays impose tighter constraints on control.
In cislunar and more distant systems, these delays make tight terrestrial
control loops increasingly impractical, increasing the need for \mbox{autonomous
operation}.

Multi-layer Earth-orbiting deployments remain within the
scope of Orbital AI as defined here, whereas
the continuum provides a common architectural basis for
broader lunar and deep-space extensions of space computing.
For cislunar systems, its models and control loops
must adapt to radiation environments, orbital geometries,
propagation delays, and autonomy requirements
while preserving four core functions: predict, rebalance, provision,
and federate.

With these adaptations, radiation-aware computing can guide networks operating under harsh exposure, limited energy, long control loops, and fragmented ownership.

%%%%%%%%%%%%%%%%%%%%%%%%%%%%%%%%%%%%%%%%%%%%%%%%%%%%%%%%%%%%%%%%%%%%%%%%%%%%%%%
\section{Conclusion}
\label{sec:conclusion}
% In this article, we proposed the Radiation-Adaptive Space Computing Continuum
% \textcolor{red}{as orbit-aware infrastructure for orbit-native AI applications.}
% The proposed framework coordinates radiation-aware workload rebalancing,
% on-demand energy provisioning, and federated space--ground orchestration, with
% networking providing the connectivity and coordination substrate across
% distributed orbital and terrestrial resources. We discussed the design
% principles and enabling mechanisms of these three components and illustrated
% their interaction through an architecture-level evaluation. The results showed
% that workload shifting alone provides limited resilience and can increase
% battery depletion when tasks are concentrated on the remaining safe satellites,
% whereas combining workload shifting with energy transfer reduces disrupted
% tasks by 92.7\% relative to no mitigation and eliminates battery depletion in
% the evaluated scenario. \textcolor{red}{These infrastructure-level results support joint computation, networking, and
% energy control as a foundation for resilient orbit-native AI.}

In this article, we presented the Radiation-Adaptive Space
Computing Continuum as an orbit-aware space
computing architecture for sustaining orbit-native AI. This framework treats the Sun as both a
driver of radiation and space-weather risks
and the primary source of locally harvested
orbital energy. We showed how orbital motion
and space weather tightly couple computation, networking,
and onboard energy constraints, motivating
resource fluidity across cooperating satellites.
To address these challenges, we detailed three
core strategies: radiation-aware workload rebalancing,
on-demand orbital energy provisioning, and federated
space--ground orchestration. We further outlined
open challenges toward deployment that
illuminates orbital intelligence between Earth and sky.

\bibliographystyle{IEEEtran}
\bibliography{ref}

\vskip -2\baselineskip plus -1fil
\begin{IEEEbiographynophoto}{Long Chen} (Member, IEEE) received the B.E. and Ph.D. degrees in Software Engineering from Shanghai Jiao Tong University, China, in 2016 and 2022, respectively. He is a assistant professor at The Hong Kong Polytechnic University. He completed his postdoctoral research at Simon Fraser University, Canada, and previously worked as a Senior Researcher at ByteDance. His research interests include space AI, efficient AI systems, and large-scale LLM infrastructure.
\end{IEEEbiographynophoto}
\vskip -2\baselineskip plus -1fil
\begin{IEEEbiographynophoto}
{Cheng Pan} (Member, IEEE) received her Ph.D. in Electrical and Computer Engineering and M.Phil. in Computer Science from the University of Hong Kong, and her B.Com. in Management Information Systems from the University of Alberta in 2016. From 2016 to 2021, she worked as a data specialist at provincial healthcare organizations in Canada. She is currently a Postdoctoral Fellow at Simon Fraser University, Canada. Her research interests include edge intelligence, multimedia systems, and distributed intelligent systems. 
\end{IEEEbiographynophoto}
\vskip -2\baselineskip plus -1fil
\begin{IEEEbiographynophoto}{Zhe Chen} (Member, IEEE) received the Ph.D. degree in computer science from Fudan University, Shangahai, China. He is currently an Assistant Professor with the School of Computer Science, Fudan University, and the Co-Founder of AIWiSe Ltd., Inc. Before joining Fudan University, he was a Research Fellow with NTU for several years and his research achievements, along with his efforts in launching products based on them, have thus earned him the 2021 ACM SIGMOBILE China Rising Star Award recently. He received the 2019 ACM SIGCOMM China Doctoral Dissertation Award for the Ph.D. degree.
\end{IEEEbiographynophoto}
\vskip -2\baselineskip plus -1fil
\begin{IEEEbiographynophoto}{Zheng Lin} (Member, IEEE) is currently a Postdoctoral Researcher at the Interdisciplinary Centre for Security, Reliability and Trust (SnT), University of Luxembourg, Luxembourg. He received the B.Eng. degree in Electronic Information Engineering from Fuzhou University in 2020, the M.Eng. degree in Electrical and Computer Engineering from Fudan University in 2023, and the Ph.D. degree in Electrical and Computer Engineering from The University of Hong Kong, China, in 2026. He was awarded the IEEE ComSoc SSC TC Technical Contribution Award and IEEE CCSB Best Paper Award in 2026, the WASA Best Paper Award, the China Hi-Tech Fair Outstanding Science \& Technology Innovation Award, and the China Institute of Communications Smart Tower Outstanding Innovation Practice in 2025, as well as the Fudan Outstanding Graduate and Shanghai Outstanding Graduate Award in 2023. He serves as a Young Professional in the IEEE Vehicular Technology Society (VTS) Ad Hoc Committee, Publicity Chair for IEEE CBDCom 2026, TPC Chair for IPOR 2026, and as a technical program committee member for several top-tier conferences, including ICML, ICLR, NeurIPS, ACM MM, AAAI, and IJCAI. His research interests include wireless networking, edge intelligence, and distributed machine learning.
\end{IEEEbiographynophoto}
\vskip -2\baselineskip plus -1fil
\begin{IEEEbiographynophoto} {Haoyuan Zhao} (Student Member, IEEE) received his B.Sc. in computing science from Simon Fraser University, British Columbia, Canada. He is currently a Ph.D. student in computing science at Simon Fraser University. His research interests include satellite networking and multimedia systems. 
\end{IEEEbiographynophoto}
\vskip -2\baselineskip plus -1fil
\begin{IEEEbiographynophoto}{Yi Ching Chou}
 received a B.B.A. in finance and a B.Sc. in computer science from Simon Fraser University, BC, Canada. Currently, he is pursuing a Ph.D. degree in computer science at Simon Fraser University and received an NSERC CGS M award. His research interests include satellite communications, computer networking, and edge computing.
\end{IEEEbiographynophoto}
\vskip -2\baselineskip plus -1fil
\begin{IEEEbiographynophoto} {Hao Fang}
    received his B.Sc. (Hons.) degree with distinction in Computing Science from Simon Fraser University, BC, Canada, in $2022$. He is currently a Ph.D. student in Computing Science at Simon Fraser University. His research areas include satellite communications and networking, particularly with multimedia systems.
\end{IEEEbiographynophoto}
\vskip -2\baselineskip plus -1fil
\begin{IEEEbiographynophoto}{Cong Zhang} (Member, IEEE)  received Ph.D. from Simon Fraser University, Canada, in 2018. He is currently a visiting researcher at Simon Fraser University. His research interests include smart energy, multimedia communications, and cloud/edge computing. His papers received the Distinguished Paper Award of IEEE ICDCS (2024) and the Best Paper Award Honorable Mention of IEEE Transactions on Multimedia (2016).
\end{IEEEbiographynophoto}
\vskip -2\baselineskip plus -1fil
\begin{IEEEbiographynophoto}{Jiangchuan Liu} (Fellow, IEEE)
received the BEng (cum laude) degree in computer science from Tsinghua University, Beijing, China, in 1999, and the PhD degree in computer science from the Hong
Kong University of Science and Technology, in 2003. He is currently a Full Professor (with University Professorship) at the School of Computing Science, Simon Fraser University, BC, Canada. He is a
a Fellow of the Royal Society of Canada, a Fellow of The Canadian Academy of Engineering, and an NSERC E.W.R. Steacie Memorial Fellow. 
\end{IEEEbiographynophoto}

\end{document}